\documentclass{JFM-FLM_Au}
\usepackage{amsmath}

\usepackage[normalem]{ulem}
\definecolor{JFMcite}{rgb}{0.10196,0.05098,0.67059}
\definecolor{JFMyear}{rgb}{0.10196,0.05098,1}
\hypersetup{citecolor=JFMcite}
\makeatletter
\newcommand{\JFMcitespace}{%
  \leaders\hrule height -.17em depth .22em
    \hskip\fontdimen2\font plus\fontdimen3\font minus\fontdimen4\font\relax}
\let\JFMnatlink\NAT@hyper@
\newcommand{\JFMcitelink}[1]{%
  \begingroup
  \let\JFMdate\NAT@date
  \def\NAT@date{\textcolor{JFMyear}{\uline{\JFMdate}}}%
  \JFMnatlink{#1}%
  \endgroup}
\let\JFMnatcite\NAT@cite
\renewcommand{\NAT@cite}[3]{%
  \color{JFMcite}\ULdepth=.22em\def\ULthickness{.05em}%
  \def\NAT@open{\uline{(}}\def\NAT@close{\uline{)}}%
  \def\NAT@sep{\uline{;}}\def\NAT@yrsep{\uline{,}}%
  \let\NAT@space\JFMcitespace \let\NAT@spacechar\JFMcitespace
  \let\NAT@hyper@\JFMcitelink
  \def\NAT@nmfmt##1{{\NAT@up\expandafter\uline##1}}%
  \JFMnatcite{#1}{#2}{#3}}
\makeatother

\graphicspath{{figures/}}

\lefttitle{S. Cao, A. Maali and Z. Zhang}
\righttitle{Measurement of elastohydrodynamic adhesion in normal lubrication}
\title{Measurement of elastohydrodynamic adhesion in normal lubrication}
\author{Shijie Cao\aff{1}, Abdelhamid Maali\aff{2} \and Zaicheng Zhang\aff{1}}
\affiliation{\aff{1}School of Physics, Beihang University, Beijing 100191, China
\aff{2}Univ. Bordeaux, CNRS, LOMA, UMR 5798, F-33405 Talence, France}
\makeatletter
\gdef\@corresau{\textbf{Corresponding authors:} Abdelhamid Maali, \href{mailto:abdelhamid.maali@u-bordeaux.fr}{abdelhamid.maali@u-bordeaux.fr}; Zaicheng Zhang, \href{mailto:zhangzaicheng@buaa.edu.cn}{zhangzaicheng@buaa.edu.cn}}
\makeatother

\makeatletter
\begingroup
  \ps@myheadings
  \global\let\oddabsfooterflag\@oddfoot
  \global\let\evenabsfooterflag\@evenfoot
  \global\let\pagelimitfooter\@evenfoot
\endgroup
\makeatother

\begin{document}
\maketitle
\begin{abstract}
We present an experimental study of elastohydrodynamic adhesion between a rigid sphere and a soft substrate immersed in a viscous liquid. Using colloidal-probe atomic force microscopy, we measure the hydrodynamic force on the sphere as it approaches and withdraws from three polydimethylsiloxane samples. Pressure in the liquid film deforms the substrate, giving rise to an additional attractive force. This elastohydrodynamic adhesion force reduces the repulsion during approach and enhances the attraction during retraction. Over a range of separations, our measurements are in reasonable quantitative agreement with weak-deformation theory for both directions of motion. On retraction, the adhesion force reaches a maximum at an intermediate separation. On approach, it increases as the separation decreases, but less rapidly than predicted. Our measurements span three orders of magnitude in substrate shear modulus and more than two in speed. When plotted against the softness parameter, the normalised adhesion forces measured on approach fall approximately on a single master curve. This collapse extends beyond the weak-deformation regime. This curve is nearly linear at small softness parameter and approaches an apparent plateau at large softness parameter.
\end{abstract}

\section{Introduction}
\label{sec:introduction}

In viscous liquids, a moving colloidal particle generates viscous stresses that can deform a nearby soft surface, modifying the surrounding flow and the hydrodynamic force on the particle~\citep{Davis1986,Sekimoto1993,VINOGRADOVA2001}. This interplay between viscous flow and elastic deformation, known as elastohydrodynamic (EHD) coupling, provides the basis of soft lubrication \citep{Skotheim2004,Skotheim2005} and connects particle dynamics, tribology and contactless rheometry \citep{Rallabandi2024}. A prominent consequence is the normal lift generated by tangential motion near a deformable surface \citep{Urzay2007,Salez2015,Pandey2016}. This lift was observed in macroscopic sliding experiments~\citep{Saintyves2016} and for micrometre-scale particles~\citep{davies2018elastohydrodynamic}, and was subsequently measured directly under nanometric confinement~\citep{Zhang2020}. Normal hydrodynamic interactions also provide a means of probing the elastic and viscoelastic properties of soft materials without solid contact \citep{Leroy2011,Leroy2012,Guan2017,Zhang2022,Bertin2022}. 
Other contactless measurements have used thermal fluctuations of an atomic force microscope (AFM) cantilever to determine the elastic modulus of living cells~\citep{Zhangpof2025} and viscocapillary deformation to determine the surface tension of air--water interfaces~\citep{BertinPRR2021}.

Viscous adhesion arises from the hydrodynamic resistance opposing the separation of two surfaces in a viscous fluid~\citep{Francis2001,Brau2016}. Whereas classical adhesive contact involves intermolecular interactions, surface energy and elastic deformation \citep{Johnson1971,israelachvili2011intermolecular}, viscous adhesion can occur without direct solid--solid contact. When one of the surfaces is deformable, the coupling between viscous flow and elastic deformation modifies the hydrodynamic resistance to separation. 
During separation, the magnitude of this hydrodynamic interaction depends on the fluid viscosity, the elastic modulus of the substrate and the separation rate. \citet{Shao2023} observed a decrease in the peak adhesive force with increasing substrate compliance and reported out-of-contact peeling during separation. For viscoelastic substrates, transient stiffening can increase the peak suction force during retraction~\citep{Rizzo2026}. In the large-deformation regime, \citet{Bertin2025} predicted that the elastic substrate can follow the retracting sphere before an abrupt snap-off. Experiments on deformable elastic structures have further shown that structural flexibility can either enhance or reduce viscous adhesion, depending on the retraction speed~\citep{Williams2026}.

Using colloidal-probe AFM, \citet{Kaveh2014} measured the hydrodynamic force between a sphere and a soft polydimethylsiloxane (PDMS) surface as a function of separation. They observed reduced repulsion during approach and enhanced attraction during retraction relative to a rigid reference. Interpreting such differences requires distinguishing the nominal separation between the sphere and the undeformed surface from the instantaneous liquid-film thickness. Using a surface force apparatus (SFA), \citet{Wang2015} showed that, at a given film thickness, substrate deformation can increase the hydrodynamic force. The extent of deformation depends on the thickness and compressibility of the elastic coating~\citep{Wang2017,Chandler2020,Essink2021}, while surface roughness can separately affect drainage~\citep{Wang2018}. The liquid-film thickness at a given nominal separation can also depend on the preceding motion of the sphere, even for a purely elastic substrate~\citep{Weekley2006,Wu2023}.

For a sphere moving normally to a rigid wall, the classical Taylor lubrication force\footnote{The origin of this drainage formula and its attribution to Taylor are discussed by \citet{Horn2000} (see reference~[38] therein).} reverses sign when the velocity is reversed at a given separation. 
\citet{Bertin2022} derived the hydrodynamic forces and torques on a sphere translating and rotating near a thick elastic substrate in the weak-deformation regime. For purely normal motion at constant velocity, their theory predicts that the leading elastic correction to the Taylor lubrication force points towards the substrate and is unchanged by velocity reversal.
Consequently, at a given nominal separation and speed, elastohydrodynamic adhesion reduces the repulsive force during approach and enhances the attractive force during retraction by the same amount. However, the extent to which this prediction remains valid as the separation decreases is less clear.

Here, we present an experimental study of elastohydrodynamic adhesion between a rigid sphere and a soft substrate immersed in a viscous fluid. Using colloidal-probe AFM, we measure the hydrodynamic drainage force as a function of nominal separation for both rigid and soft surfaces. We obtain the adhesion force by subtracting the drag measured near the soft substrate from the Taylor lubrication force. The Taylor force is calculated using the nominal separation and instantaneous velocity from the same measurement. We examine the range of separations over which weak-deformation theory describes the adhesion force on both approach and retraction. On approach, we also investigate whether a single softness parameter accounts for the effects of velocity and substrate stiffness. 
\section{Experimental setup}
\label{sec:experimental_setup}
\begin{figure}[htb]
    \centering
    \includegraphics[width=\columnwidth]{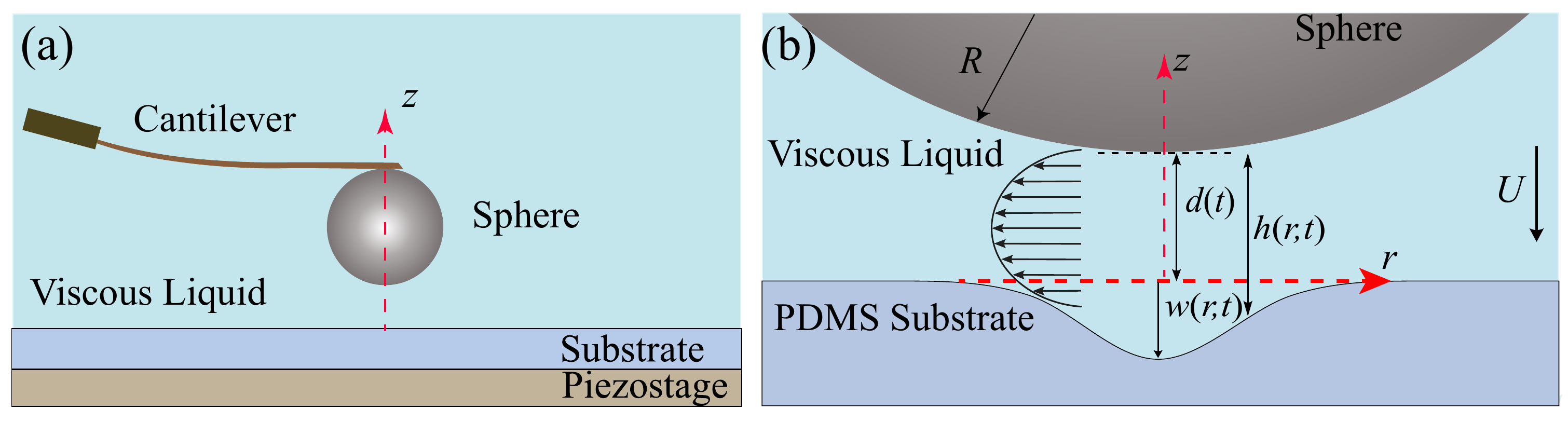}
    \caption{\textbf{Colloidal-probe AFM geometry.} (a) A sphere of radius $R$ attached to the cantilever is immersed in a viscous liquid above a substrate mounted on a piezo stage. (b) During approach ($U=\dot d<0$), the lubrication pressure deforms the PDMS sample. The nominal separation $d(t)$ is defined relative to the undeformed surface (horizontal red dashed line). Here, $h(r,t)$ is the local liquid-film thickness and $w(r,t)$ is the surface displacement, taken positive into the substrate.}
    \label{fig:fig1}
\end{figure}

Figure~\ref{fig:fig1} shows the colloidal-probe AFM geometry used to measure normal forces during approach and retraction. A borosilicate sphere of radius $R$ was glued to the free end of a cantilever and immersed in silicone oil of dynamic viscosity $\eta=0.097\,\mathrm{Pa\,s}$, above either a PDMS sample or a rigid mica surface, the latter serving as a reference substrate. All measurements were performed at room temperature using a Bruker BioScope AFM equipped with a DTFML-DD-HE liquid cantilever holder. The substrate was mounted on a NanoT-series multiaxis piezo stage (Mad City Labs), driven by a triangular signal from a function generator. This enabled controlled motion of the substrate towards and away from the colloidal probe over a fixed displacement range. 

The PDMS samples were prepared using Sylgard 184 (Dow Corning) with base-to-curing-agent mass ratios of $10{:}1$, $20{:}1$ and $70{:}1$, denoted by PDMS10, PDMS20 and PDMS70, respectively. After vacuum degassing, a drop of each mixture was deposited onto a $24\,\mathrm{mm}\times24\,\mathrm{mm}$ glass coverslip and spin-coated for $1\,\mathrm{min}$. The samples were then cured at $50\,^{\circ}\mathrm{C}$ for $24\,\mathrm{h}$, yielding a thickness of $H=(100\pm10)\,\mu\mathrm{m}$. We determined Young's modulus $E$ in situ by fitting indentation force curves to the Hertz model~\citep{Zhang2020, Zhang2022}. For PDMS10, PDMS20 and PDMS70, we obtained $(1455\pm100)$, $(600\pm50)$ and $(1.3\pm0.1)\,\mathrm{kPa}$, respectively. We treated the samples as incompressible, with Poisson ratio $\nu=0.5$, so that the shear modulus is $G=E/3$.

During each cycle, we recorded the cantilever deflection $Z_c$. We calibrated the spring constant $k_c$ by the drainage method on mica, using the Taylor lubrication law~\citep{craig2001situ}. The normal force $F=k_c Z_c$ is positive away from the substrate.
For PDMS10 and PDMS20, we used a probe with $R=(55.0\pm0.5)\,\mu\mathrm{m}$ and $k_c=(105\pm5)\,\mathrm{N\,m^{-1}}$. Drive frequencies of 1 and 2~Hz gave stage displacement velocities of approximately 76.5 and $152\,\mu\mathrm{m\,s^{-1}}$, respectively. For the softer PDMS70 sample, we used a second probe with \mbox{$R=(56.5\pm0.5)\,\mu\mathrm{m}$} and \mbox{$k_c=(0.11\pm0.05)\,\mathrm{N\,m^{-1}}$}. Drive frequencies of 0.01, 0.02, 0.05 and 0.1~Hz gave stage displacement velocities of approximately 0.77, 1.55, 3.87 and $7.74\,\mu\mathrm{m\,s^{-1}}$, respectively.

\begin{figure}[tb]
    \centering
    \includegraphics[width=0.8\columnwidth]{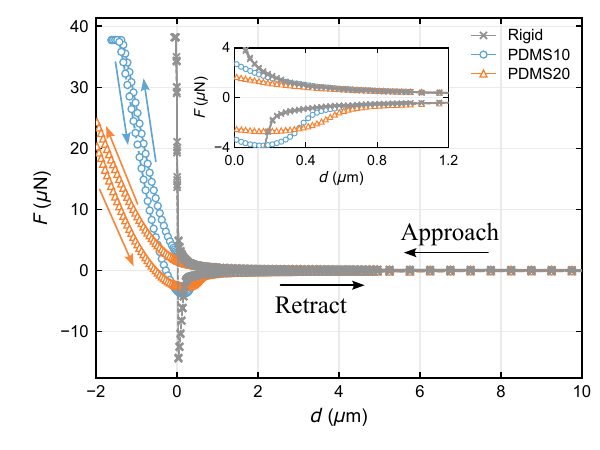}
    \caption{\textbf{Normal force $F$ as a function of nominal separation $d$ for mica, PDMS10 and PDMS20 at a drive frequency of 1~Hz.} Solid and dashed lines denote approach and retraction, respectively. Symbols represent the median force in each separation bin. Negative values of $d$ correspond to nominal indentation relative to the undeformed surface. The inset shows the force curves at small separations ($0\leq d\leq 1.2\,\mu\mathrm{m}$) on an expanded scale.}
    \label{fig:fig2}
\end{figure}

We denote by $d(t)$ the nominal separation between the sphere and the undeformed substrate. The instantaneous relative velocity $U=\dot d$ is negative on approach and positive on retraction. Because the cantilever deflects during a ramp, $U$ can vary even at constant stage velocity~\citep{Vinogradova2003}.
Figure~\ref{fig:fig2} shows typical force--distance curves measured during approach and retraction on mica, PDMS10 and PDMS20 at a drive frequency of 1~Hz.
We determined the distance origin for the PDMS measurements by aligning the $-F/U$ curves with those for mica in the far field, as illustrated in figure~\ref{fig:fig3}.
As a result, the force curves obtained for the three surfaces nearly overlap at large separations. At smaller separations, the repulsive force during approach is reduced on both PDMS samples compared with mica, whereas the attractive force during retraction is enhanced over a range of separations (see inset in figure~\ref{fig:fig2}).

\section{Theoretical framework}
\label{sec:theoretical_framework}

For a sphere moving normally to a rigid wall in the lubrication limit $d\ll R$, the Taylor lubrication force~\citep{Horn2000} is
\begin{equation}
 F_0=-\frac{6\pi\eta R^2}{d}U.
 \label{eq:rigid_force}
\end{equation}
The corresponding hydrodynamic drag coefficient, $\gamma_0(d)=-F_0/U=6\pi\eta R^2/d$, is independent of $U$.

When the substrate is deformable, the lubrication pressure induces a surface displacement $w(r,t)$ (figure~\ref{fig:fig1}\textit{b}). The local liquid-film thickness is then
$h(r,t)=d(t)+r^2/(2R)+w(r,t)$, where $d(t)$ denotes the nominal separation relative to the undeformed surface. This change in gap geometry alters the hydrodynamic resistance to flow and gives rise to an elastohydrodynamic correction to the lubrication force~\citep{Karan2021}.

For purely normal motion of a sphere near a thick, incompressible elastic substrate of shear modulus $G$, the expression derived by \citet{Bertin2022} reduces to
\begin{equation}
\begin{aligned}
 F=F_0
 &-\frac{3915\pi^3}{2048\sqrt{2}}\frac{\eta^2}{G}
   \left(\frac{R}{d}\right)^{7/2} U^2
 &+\frac{27\pi^3}{32\sqrt{2}}\frac{\eta^2R}{G}
   \left(\frac{R}{d}\right)^{5/2}\dot U .
\end{aligned}
\label{eq:ehd_force}
\end{equation}

Equation~\eqref{eq:ehd_force} results from a leading-order expansion of the Reynolds lubrication equation in the weak-deformation limit, characterised by $\kappa_n\ll1$. The dimensionless softness parameter $\kappa_n$ for normal motion is defined as
\begin{equation}
 \kappa_n\equiv\frac{\eta |U|R^{3/2}}{Gd^{5/2}}.
 \label{eq:kappa_n}
\end{equation}
Related measures of softness include the dimensionless compliance~\citep{Bertin2022} and the elasticity parameter~\citep{KarnalPRL2023}.

For a thick, incompressible elastic substrate, the normal stiffness over the lubrication region scales as $\sim E^*(Rd)^{1/2}$~\citep{Leroy2012}, where $E^*=E/(1-\nu^2)$ is the reduced Young’s modulus. Dividing $|F_0|$ by this stiffness gives
\begin{equation}
 |w|\sim\frac{|F_0|}{E^*(Rd)^{1/2}}
 \sim\frac{\eta |U|R^{3/2}}{Gd^{3/2}}.
\end{equation}
Thus, $|w|/d\sim\kappa_n$, indicating that $\kappa_n$ measures the substrate deformation relative to the nominal separation.

The elastohydrodynamic correction in \eqref{eq:ehd_force} comprises two terms proportional to $U^2$ and $\dot U$, respectively. The ratio of their magnitudes is $|F_{\dot U}|/|F_{U^2}|
 =(64 d|\dot U|)/(145 U^2)$.
When this ratio is small, the quadratic term dominates and is negative in either direction of motion.

For convenience, we write the elastohydrodynamic adhesion force as:
\begin{equation}
 F-F_0=-F_{\mathrm{EHA}},
 \label{eq:method_forces}
\end{equation}
where $F$ is the normal force measured near the soft substrate and $F_0$ is the Taylor lubrication force evaluated at the same nominal separation $d$ and instantaneous relative velocity $U$. At constant velocity, \eqref{eq:ehd_force} gives the expression for the magnitude of the adhesion force:
\begin{equation}
 F_{\mathrm{EHA}}
 =\frac{3915\pi^3}{2048\sqrt{2}}
 \frac{\eta^2}{G}
 \left(\frac{R}{d}\right)^{7/2}U^2.
 \label{eq:ehadh_force}
\end{equation}
At a fixed separation, reversing the velocity changes the sign of the Taylor force $F_0$ but leaves $F_{\mathrm{EHA}}$ unchanged and positive, since the latter depends on $U^2$. Thus, while the hydrodynamic force near a rigid wall is antisymmetric under velocity reversal, the force near a soft substrate departs from this symmetry. In particular, the elastohydrodynamic correction $-F_{\mathrm{EHA}}$ is attractive during both approach and retraction, leading to an asymmetry between the corresponding force curves even for a linearly elastic substrate.

Finally, combining~\eqref{eq:rigid_force}, \eqref{eq:ehadh_force} and~\eqref{eq:kappa_n}, we obtain, in the weak-deformation limit ($\kappa_n\ll1$),
\begin{equation}
 \frac{F_{\mathrm{EHA}}}{|F_0|}
 \simeq\frac{1305\pi^2}{4096\sqrt{2}}\kappa_n
 \simeq 2.2235\,\kappa_n.
 \label{eq:master_prediction}
\end{equation}
Thus, the normalised adhesion force is proportional to the softness parameter for normal motion.
\section{Results and discussion}
\label{sec:results_discussion}

\subsection{Drainage near rigid and soft surfaces}
\label{sec:drainage}
\begin{figure}[tb]
    \centering
    \includegraphics[width=\textwidth]{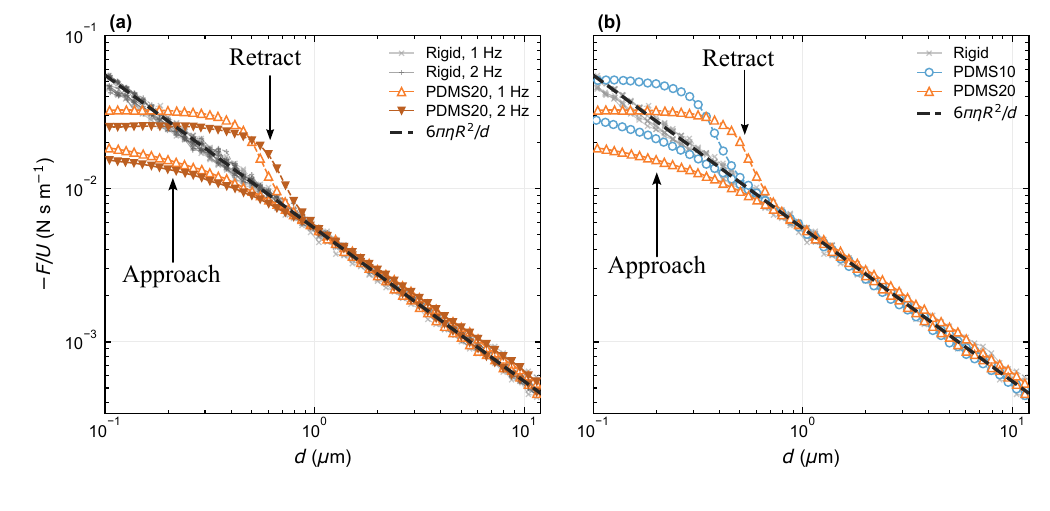}
    \caption{\textbf{Hydrodynamic drag coefficient $\gamma=-F/U$ as a function of nominal separation $d$.} (a) Mica and PDMS20 at drive frequencies of 1 and 2~Hz. (b) Mica, PDMS10 and PDMS20 at 1~Hz. Symbols represent the median value of $\gamma$ in each separation bin.
    Solid and dashed lines joining the symbols denote approach and retraction, respectively. The black dashed line shows the Taylor prediction $\gamma_0(d)=6\pi\eta R^2/d$.}
    \label{fig:fig3}
\end{figure}

The measurements in figure~\ref{fig:fig2} were performed at the same imposed velocity (controlled by the piezo stage). At large separations, the cantilever deflection $Z_c$ varies slowly and the relative speed $|U|$ is close to the imposed stage velocity. At smaller separations, $Z_c$ changes at different rates on mica and PDMS. To account for the resulting differences in the instantaneous relative velocity, we compare the measured drag coefficient $\gamma=-F/U$ (figure~\ref{fig:fig3}).
After subtracting the far-field contribution from Stokes drag on the sphere and viscous drag on the cantilever, we find that the mica data at 1 and 2~Hz closely follow the Taylor prediction $\gamma_0(d)$ on both approach and retraction.

 At sufficiently large separations within the lubrication regime, the elastohydrodynamic coupling is weak. The correction terms in~\eqref{eq:ehd_force} are therefore small compared with the Taylor force, so that $F\simeq F_0$. It follows from~\eqref{eq:rigid_force} that $\gamma\simeq {\gamma_0(d)}=6\pi\eta R^2/d$ for both PDMS and mica. 
 We exploit this  dependence on $d$ to determine the distance origin for each PDMS data set. The approach and retraction curves for PDMS are shifted along the $d$-axis to match the corresponding mica curves in the far-field region.
 
With the distance origin thus fixed, the drag coefficient on PDMS20 falls below that on mica as $d$ decreases during approach (figure~\ref{fig:fig3}\textit{a}). The reduction is more pronounced at 2~Hz than at 1~Hz. On retraction, $\gamma$ exceeds that on mica over the range of separations $d\simeq0.3$--$0.5\,\mu\mathrm{m}$ at both driving rates. At smaller separations, $\gamma$ approaches a plateau on PDMS20 but continues to rise on mica.
Figure~\ref{fig:fig3}\textit{b} compares the two soft samples at 1~Hz.
On approach, the softer PDMS20 sample exhibits a larger reduction in $\gamma$ than PDMS10.
On retraction, both samples exceed the rigid reference at $d\simeq0.45\,\mu\mathrm{m}$, with a larger excess for PDMS20.
Their ordering reverses by $d\simeq0.3\,\mu\mathrm{m}$, where PDMS10 has the higher drag coefficient.

\subsection{Adhesion during approach and retraction}
\label{sec:adhesion}
\begin{figure}[tb]
    \centering
    \includegraphics[width=\textwidth]{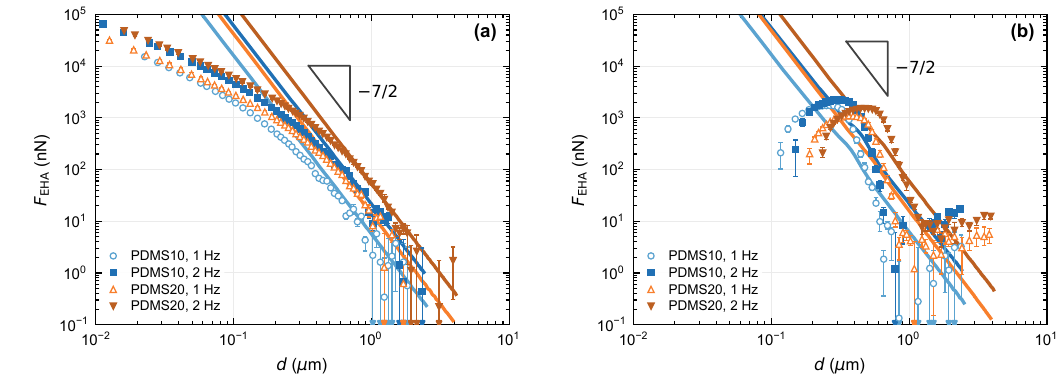}
    \caption{\textbf{Magnitude of the elastohydrodynamic adhesion force $F_{\mathrm{EHA}}$ plotted versus nominal separation $d$ during (a) approach and (b) retraction.} For both PDMS10 (blue) and PDMS20 (orange), open and filled symbols denote measurements at 1 and 2~Hz, respectively. Symbols represent the median of $F_{\mathrm{EHA}}$ in each separation bin, and vertical bars indicate the interquartile range. Only positive median values are shown on the logarithmic axes. Solid curves represent the weak-deformation prediction for $F_{\mathrm{EHA}}$ obtained from~\eqref{eq:ehadh_force}, evaluated using the measured instantaneous relative velocity on both approach and retraction, without fitting. The slope triangles indicate the predicted $d^{-7/2}$ dependence at constant velocity. Downward triangles at the lower axis limit indicate truncated error bars.}
    \label{fig:fig4}
\end{figure}

The reduction in the drag coefficient during approach and its increase over an interval of separations during retraction (figure~\ref{fig:fig3}) both reflect an attractive contribution to the hydrodynamic force. To quantify this contribution, we compare the force measured on PDMS with the rigid-wall lubrication force evaluated at the same nominal separation and instantaneous relative velocity, using the calibration on mica.
Figure~\ref{fig:fig4} shows $F_{\mathrm{EHA}}$ as a function of nominal separation $d$ during approach and retraction for PDMS10 and PDMS20 at 1 and 2~Hz. 

At large separations, the measured relative velocity varies little on the time scale $d/|U|$. The acceleration term in~\eqref{eq:ehd_force} is therefore small compared with the quadratic term. The measured values of $F_{\mathrm{EHA}}$ agree reasonably well with the weak-deformation prediction~\eqref{eq:ehadh_force} on approach, whereas the agreement on retraction is restricted to a narrower range of separations~\citep{Bertin2022}. As the separation decreases, $F_{\mathrm{EHA}}$ on approach continues to increase but falls progressively below this prediction (figure~\ref{fig:fig4}\textit{a}). On retraction, it exhibits a maximum at $d\simeq0.25$--$0.50\,\mu\mathrm{m}$, depending on the experimental conditions (figure~\ref{fig:fig4}\textit{b}). At small separations, $F_{\mathrm{EHA}}$ can become negative, although the measured force remains attractive.

Retraction begins with the sample profile established during approach. The normal force can relax even at a fixed nominal separation following approach~\citep{Liu2022}. As fluid redistributes and the substrate recovers elastically, the local liquid-film thickness can differ between branches at the same nominal separation~\citep{Wu2023}. Experiments resolving both force and film thickness have identified out-of-contact peeling during withdrawal~\citep{Shao2023}, while nonlinear theory predicts sticking followed by rapid snap-off with a liquid film maintained between the solids~\citep{Bertin2025,Rizzo2026}. The present force measurements alone cannot establish whether solid contact occurs or identify the mechanism responsible for the maximum on retraction. 

\subsection{Softness scaling on approach}
\label{sec:softness_scaling}
\begin{figure}[!ht]
    \centering
    \includegraphics[width=0.8\columnwidth]{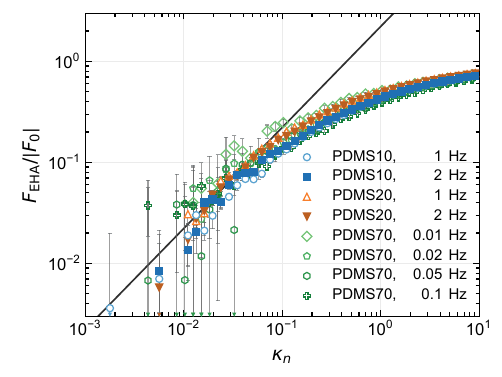}
    \caption{\textbf{Normalised adhesion force $F_{\mathrm{EHA}}/|F_0|$ as a function of the softness parameter $\kappa_n$ on approach.} Blue, orange and green symbols correspond to PDMS10, PDMS20 and PDMS70, respectively. For each sample and drive frequency, symbols represent the mean of $F_{\mathrm{EHA}}/|F_0|$ within each $\kappa_n$ bin. Only positive means are shown. Vertical bars indicate one standard deviation about the mean and exclude uncertainties in calibration, material properties and the separation origin. Downward triangles at the lower axis limit indicate truncated error bars. The solid line represents the weak-deformation prediction $F_{\mathrm{EHA}}/|F_0|\simeq 2.2235\,\kappa_n$ from~\eqref{eq:master_prediction}, with no adjustable parameters.}
    \label{fig:fig5}
\end{figure}

To compare measurements obtained with different probes and at different velocities, we normalise $F_{\mathrm{EHA}}$ on approach by $|F_0|$, calculated from~\eqref{eq:rigid_force} using the liquid viscosity and the radius of each sphere. 
To investigate the effect of substrate stiffness over a wider range, we also performed measurements on the softer PDMS70 sample.
Figure~\ref{fig:fig5} shows the normalised adhesion force $F_{\mathrm{EHA}}/|F_0|$ as a function of the softness parameter $\kappa_n$.
Across the three samples, the shear moduli range from $0.43$ to $485\,\mathrm{kPa}$ and the approach speeds from $0.71$ to $150\,\mu\mathrm{m\,s^{-1}}$. Despite these large variations, the data fall approximately on a single master curve.

In the weak-deformation regime, $\kappa_n\ll 1$, the normalised adhesion force agrees reasonably well with the prediction $F_{\mathrm{EHA}}/|F_0| \simeq 2.2235\,\kappa_n$ (solid line in figure~\ref{fig:fig5}). Thus, the dependence of $F_{\mathrm{EHA}}$ on velocity and substrate stiffness observed in figure~\ref{fig:fig4}\textit{a} can be accounted for by the softness parameter.
At larger $\kappa_n$, $F_{\mathrm{EHA}}/|F_0|$ increases more slowly than predicted and approaches an apparent plateau, although $F_{\mathrm{EHA}}$ continues to increase as the separation decreases (figure~\ref{fig:fig4}\textit{a}). The softness parameter thus remains relevant well beyond the weak-deformation regime in which it was originally introduced.
\section{Conclusions}
\label{sec:conclusions}
We have investigated the elastohydrodynamic adhesion force on a rigid sphere approaching and withdrawing from a soft substrate in a viscous liquid. Over a range of separations, the measured adhesion force is in reasonable quantitative agreement with weak-deformation theory for both directions of motion. On approach, $F_{\mathrm{EHA}}$ increases less rapidly than predicted at small separations. On retraction, it reaches a maximum at an intermediate separation. At the smallest separations, snap-off may make it difficult to isolate the elastohydrodynamic contribution.

The measurements span three orders of magnitude in substrate shear modulus and more than two in speed. For all three substrates, the data on approach fall approximately on a single master curve of $F_{\mathrm{EHA}}/|F_0|$ versus $\kappa_n$, even beyond the weak-deformation regime. At small $\kappa_n$, this ratio increases nearly linearly, as predicted. At large $\kappa_n$, it approaches a saturation plateau, although $F_{\mathrm{EHA}}$ continues to increase with decreasing separation.

\begin{bmhead}[Acknowledgements.]
The authors used OpenAI Codex (GPT-6.0 Astra) to assist in drafting and revising the manuscript.
\end{bmhead}

\begin{bmhead}[Funding.]
Z.Z. acknowledges support from the National Natural Science Foundation of China (grant number 12404234) and the Beijing Natural Science Foundation (grant number 2262016). A.M. thank the French National Research Agency for the supporting grants MS-DOS (Grant No. ANR-25-CE06-3953-02).
\end{bmhead}

\begin{bmhead}[Declaration of Interests.]
The authors report no conflict of interest.
\end{bmhead}

\begin{bmhead}[Data availability statement.]
The data that support the findings of this study are available from the corresponding authors upon reasonable request.
\end{bmhead}
\bibliographystyle{jfm}
\bibliography{references}
\end{document}